# Heterogeneous Precipitation Hardening to Enhance Strength–Ductility Synergy in an Al–Cu Alloy with 1 at% of Copper

Runchen Zhou[1,2], Zenji Horita[3,4,5], Yoji Mine[5,6], Isabelle Martin[7], Lazar Vucicevic[7], Kaveh Edalati[1,2,*]

[1] WPI, International Institute for Carbon-Neutral Energy Research (WPI-I2CNER), Kyushu University, Fukuoka 819-0395, Japan
[2] Department of Automotive Science, Graduate School of Integrated Frontier Sciences, Kyushu University, Fukuoka 819-0395, Japan
[3] Synchrotron Light Application Center, Saga University, Saga 840-8502, Japan
[4] School of Engineering, Kyushu Institute of Technology, Kitakyushu 804-8550, Japan
5 Magnesium Research Center (MRC), Kumamoto University, Kumamoto 860-8555, Japan
[6] Department of Materials Science and Engineering, Kumamoto University, Kumamoto 860-8555, Japan
[7] CAMECA Instruments Inc., Fitchburg WI 53711, USA

Breaking the strength–ductility trade-off remains a major challenge in the development of lightweight, high-strength aluminum alloys for the automotive and aerospace sectors. In this study, an Al–Cu system was used to achieve a good balance between strength (605 MPa with only 1 at% Cu) and ductility (5% uniform elongation). The strategy used is heterogeneous precipitation hardening, which is induced via high-pressure torsion (HPT) and solid-state reactive diffusion. Aluminum powder is mixed with 1 and 2 at% of copper by ultra-severe plastic deformation at room temperature under 6 GPa with up to 1000 HPT rotations. Microstructural characterizations via scanning electron microscopy, transmission electron microscopy and atom probe tomography reveal that various intermetallics ($Al_2Cu$, AlCu and $Al_4Cu_9$) are formed in situ with a fast interdiffusion rate comparable to surface diffusion. At an intermediate deformation stage, HPT triggers the fragmentation of intermetallic layers into micro- to nano-scale particles, yielding a typical heterogeneous structure composed of intermetallic-dense "hard zones" and particle-free "soft zones". This structural design effectively activates a cooperative back-stress mechanism that preserves macroscopic ductility. With further deformation, the distribution of particles becomes more uniform, leading to a loss of ductility. In addition to intermetallic formation, ultrafine grains, dislocations, solute supersaturation and grain boundary segregation contribute to the mechanical properties of these alloys. While this strength-ductility synergy is achieved in Al – 1 % Cu, Al – 2% Cu with a larger fraction of intermetallics exhibits brittle behavior. These findings provide a pathway to regulate heterogeneous precipitates to manufacture high-performance lightweight structural materials.

*Corresponding author (email: kaveh.edalati@kyudai.jp)

# 1. Introduction

With the rapid development of the electric vehicle (EV) industry, the automotive sector is undergoing a significant transition. As global initiatives push for reduced carbon emissions and improved energy efficiency to combat climate change, the shift from internal combustion engines to electric powertrains has accelerated [1-3]. This monumental transition imposes new engineering constraints, particularly regarding the overall mass of the vehicle. Electric vehicles are inherently heavier due to the massive weight of lithium-ion battery packs. This increased mass directly impacts the energy consumption of vehicles, operational range and dynamic handling capabilities [4,5]. Therefore, the demand for lightweight structural materials has become increasingly urgent in the automotive sector, similar to aerospace applications [6]. Aluminum alloys are prime candidates for producing lightweight automotive body-in-white structures, battery enclosures and chassis components due to their excellent strength-to-weight ratio, corrosion resistance and recyclability [7]. Currently, the strengthening mechanisms of aluminum alloys mainly include solid solution strengthening [8], grain refinement strengthening [9] and precipitation hardening [10].

As one of the main strengthening mechanisms, precipitation hardening, first discovered by Alfred Wilm over a century ago, has been one of the most effective methods for improving the strength of heat-treatable aluminum alloys [11-14]. Through proper solutionizing, quenching and artificial aging, a finely dispersed network of nanometer-scale precipitates is formed. These precipitates can effectively impede dislocation motion through either shearing or Orowan bypassing mechanisms [15-17]. This traditional thermal processing relies on nucleation and growth thermodynamics, which naturally results in a highly uniform spatial distribution of intermetallic particles across the metallic matrix [18]. Conventional precipitation hardening with a homogeneous distribution of intermetallic particles, while significantly enhancing strength, often leads to a sharp decrease in ductility [19]. A highly uniform distribution of hard precipitates restricts the mean free path of mobile dislocations and limits the capacity of the material to accumulate dislocations during deformation, causing early strain localization and premature necking and failure [20].

As another strategy for strengthening, in recent years, severe plastic deformation (SPD) techniques such as high-pressure torsion (HPT), accumulative roll-bonding (ARB) and equal-channel angular pressing (ECAP) have been extensively developed to refine grain sizes into the sub-micrometer or nanometer regime to push the boundaries of strength [21,22]. While ultrafine-grained (UFG) materials produced by SPD exhibit exceptionally high yield strengths due to the Hall-Petch effect [23], they typically suffer from limited uniform elongation caused by early plastic instability and reduced strain hardening capacity. The grain boundaries in UFG materials act as dislocation sinks, further diminishing the ability of the material to deform uniformly [24]. Developing a microstructural design that maximizes the strengthening mechanisms without compromising the ductility of the material remains a core challenge in modern metallurgy.

To address the strength-ductility trade-off, heterostructured materials containing “soft zones” and hard zones” have received close attention in recent years [25,26]. Heterostructured materials achieve superior mechanical properties by incorporating zones with dramatic differences in yield strength, which generate significant long-range internal stresses, or back stresses, during plastic deformation. This back stress acts as a hardening mechanism that effectively raises the flow stress, thereby increasing the overall strength, while simultaneously promoting strain hardening to delay plastic instability. Consequently, this synergistic combination of back-stress strengthening and enhanced strain hardening allows heterostructured materials to break the traditional strength-ductility trade-off. To overcome the strength-ductility trade-off inherent in both conventional precipitation-hardened and UFG materials, a recent study has shown that heterogeneous distribution of $Al_2Au$ particles in an SPD-processed Al–Au system can improve tensile ductility while maintaining good strength [27]. Despite this report on a model Al–Au system, the effect of heterogeneous distribution of intermetallics on strength-ductility synergy has not been examined in conventional aluminum alloys such as the Al–Cu ones, which have higher strengths and lower prices. Moreover, although there are numerous attempts on HPT processing of the Al–Cu system [28,29] and its relevant alloys [21,26], none of these studies attempted to examine the effect of heterogeneity on mechanical properties.

In this study, the term ‘heterogeneous precipitation hardening’ is used to describe strengthening by a non-uniform distribution of intermetallic precipitates. This heterogeneous arrangement cannot currently be obtained by conventional solution treatment and artificial aging, because homogeneous nucleation and growth naturally produce a uniform precipitate distribution. Instead, it is achieved here through mechanically induced reactive interdiffusion during HPT, which forms intermetallic precipitates in a heterogeneous hard/soft zone configuration. This terminology is therefore distinct from classical precipitation hardening in terms of the processing route, while the strengthening effect still arises from the precipitates.

This work, thus, investigates the formation of heterogeneous intermetallic particles in the Al–Cu system via HPT, with particular emphasis on the critical role of heterogeneous intermetallic distribution in achieving strength–ductility synergy. Copper is used in this study as it is a classic, highly abundant alloying element for aluminum, which is used extensively in the commercial 2xxx series alloys, and forms various intermetallics, including the well-known $Al_2Cu$ ($\theta$ phase) [30]. Although it is hard to achieve heterogeneous precipitates by using conventional solutionizing, quenching and artificial aging, the inherent low solubility of aluminum and copper, coupled with their fast interdiffusion during SPD [28,31], suggests a solution to achieve heterogeneous intermetallic particle distribution by HPT processing of aluminum and copper powders. Through detailed microstructural characterization and mechanical testing, it is found that heterogeneous precipitation hardening is effective in addressing the strength-ductility trade-off in high-strength aluminum alloys.

## 3. Experimental Procedures

To produce the unique heterogeneous microstructure of the Al–Cu alloy, high-purity aluminum powder (99.99%) was mechanically mixed with 1 at% and 2 at% of high-purity copper powder (99.99%) using a pestle and mortar. After thorough mixing for 30 minutes in acetone to ensure an even initial distribution, the acetone was evaporated. The dried powder mixture was then uniaxially compressed into solid discs with a diameter of 10 mm and a thickness of 0.9 mm under an applied pressure of 400 MPa.

The compressed discs were subsequently processed using the HPT method to induce ultra-SPD [22]. The HPT processing was conducted at room temperature under a quasi-hydrostatic pressure of 6 GPa. The lower anvil was rotated at a constant speed of 1 rotation per minute (rpm), and samples were subjected to varying deformation levels of $N$ = 1, 10, 100 and 1000 rotations to capture the complete microstructural evolution.

For the assessment of solid-state reactions and phase transformations, X-ray diffraction (XRD) was employed. The processed discs were mechanically polished on both surfaces to a mirror-like finish and analyzed using a Cu K$\alpha$ X-ray source. The acceleration voltage was set to 45 kV and the anode current to 40 mA, with a scanning step of 0.05° and a scanning speed of 2 °/min. The resulting XRD profiles were carefully analyzed to track the dissolution of copper and the formation of intermetallic phases.

To evaluate the mechanical hardening response, Vickers microhardness measurements were performed on the upper mirror-like surface of the discs. A load of 0.1 N was applied with a dwell time of 15 seconds. Measurements were systematically taken at multiple radial positions, specifically at distances of 0.1, 1, 2, 3 and 4 mm from the center of the disc, to obtain the hardness distribution as a function of the applied shear strain.

Microstructural evolution at the micrometer scale was examined using scanning electron microscopy (SEM) operated in back-scattered electron (BSE) mode with an acceleration voltage of 15 kV. Observations were conducted at the center ($r = 0$ mm), middle ($r = 2.5$ mm) and edge ($r = 5.0$ mm) of the discs. Energy-dispersive X-ray spectroscopy (EDS) was also utilized to map the elemental distribution of copper within the aluminum matrix.

For nanostructural characterization, transmission electron microscopy (TEM) and scanning-transmission electron microscopy (STEM) were conducted using a JEM-2100F microscope operated at an acceleration voltage of 200 kV. The samples were analyzed using bright-field (BF), dark-field (DF), selected area electron diffraction (SAED), high-angle annular dark-field (HAADF) and high-resolution TEM (HRTEM) imaging, supplemented by EDS for precise chemical mapping. Thin foils for TEM analysis were prepared by extracting circular disks (1.5 mm in radius) from regions located 2–5 mm away from the disc center. These specimens were mechanically polished to a thickness of 0.15 mm, followed by electrochemical thinning to achieve electron transparency using an electrolyte of 20 vol% $HNO_3$ and 80 vol% $CH_3OH$ at 263 K under an applied potential of 12 V. Before TEM characterization, the thin foils underwent a 15 min final cleaning step via ion milling operated at 5 kV with an incidence angle of ±5°.

To elucidate the elemental distribution at the atomic scale, atom probe tomography (APT) was performed. Needle-shaped APT specimens were prepared using a focused ion beam (FIB) lift-out technique, with the local region of interest selected at $r = 4.0$ mm from the center of the HPT-processed discs. The APT analysis was carried out using a state-of-the-art CAMECA LEAP 6000 XR instrument. The measurements were conducted under an ultra-high vacuum environment at a cryogenic temperature of 30 K to ensure specimen stability and controlled field evaporation. Laser and voltage pulsing were applied at a pulse frequency of 200 kHz with a pulse fraction of 20%. Three-dimensional (3D) spatial reconstructions and subsequent one-dimensional (1D) quantitative data analyses, including compositional mapping and proximity histograms, were executed using the CAMECA APSuite software package.

Finally, to determine the strength and ductility relationship, miniature dog-bone-shaped tensile specimens were cut from the processed discs using an electrical discharge machine. The specimens featured a gauge length of 1.5 mm, a gauge width of 0.6 mm and a thickness of 0.6 mm, with the center of the gauge located 2 mm away from the disc center. Tensile testing was performed to failure at a constant displacement speed corresponding to an initial strain rate of $5.5 \times 10^{-4}$ $s^{-1}$.

It should be noted that the characterization positions differ slightly among the techniques: the tensile gauge is centered at a radius of $r = 2$ mm, the hardness data were collected at $r = 0.1–4$ mm, SEM observations were made at $r = 0$, 2.5 and 5.0 mm, and TEM/APT specimens were taken at $r = 3.0–4.0$ mm. Although the shear strain $\gamma$ ($\gamma = 2\pi rN/h$, where $r$, $N$ and $h$ are the distance from the disc center, HPT rotations and the disc height, respectively [21]) varies linearly with radius, these small positional differences correspond to insignificant changes in strain when compared to significant strain changes caused by logarithmic variations of HPT rotations ($N = 1$, 10, 100 and 1000).

# 4. Results

The XRD results are shown in Fig. 1 for (a, c, e) Al – 1%Cu and (b, d, f) Al – 2% Cu, where (a) and (b) are overall diffraction patterns, (c) and (d) are magnified peaks for the (111) atomic plane of aluminum and (e) and (f) are magnified views of the (111) peak of copper. All samples show the XRD profiles of aluminum with a face-centered cubic (FCC) structure, but some detailed changes gradually occur with increasing HPT rotations. The diffraction peaks of aluminum shift toward higher angles, indicating that copper atoms gradually dissolve into the aluminum matrix, despite their immiscibility at ambient temperature. Meanwhile, the aluminum peaks become broader with increasing HPT rotations (Fig. 1). This peak broadening is a classic characteristic of SPD, reflecting the massive multiplication of dislocations and the breakdown of crystallites into the UFG regime [32]. The XRD results show that with increasing HPT rotations, the diffraction peaks of copper gradually weaken and eventually disappear. After a single rotation ($N = 1$), distinct peaks corresponding to the pure copper phase are still clearly visible, indicating that minor mechanical mixing occurs. However, as the deformation progresses to $N = 10$ and beyond, the intensity of these pure copper peaks drops precipitously, demonstrating the rapid consumption of the elemental copper phase. After $N = 100$ and $N = 1000$, the peak of pure copper completely disappears, indicating that copper is fully involved in solid-state reactions to form a supersaturated aluminum solution of Al–Cu intermetallics. Detailed analyses provided no XRD peaks for the intermetallic phases, possibly due to their low fractions.

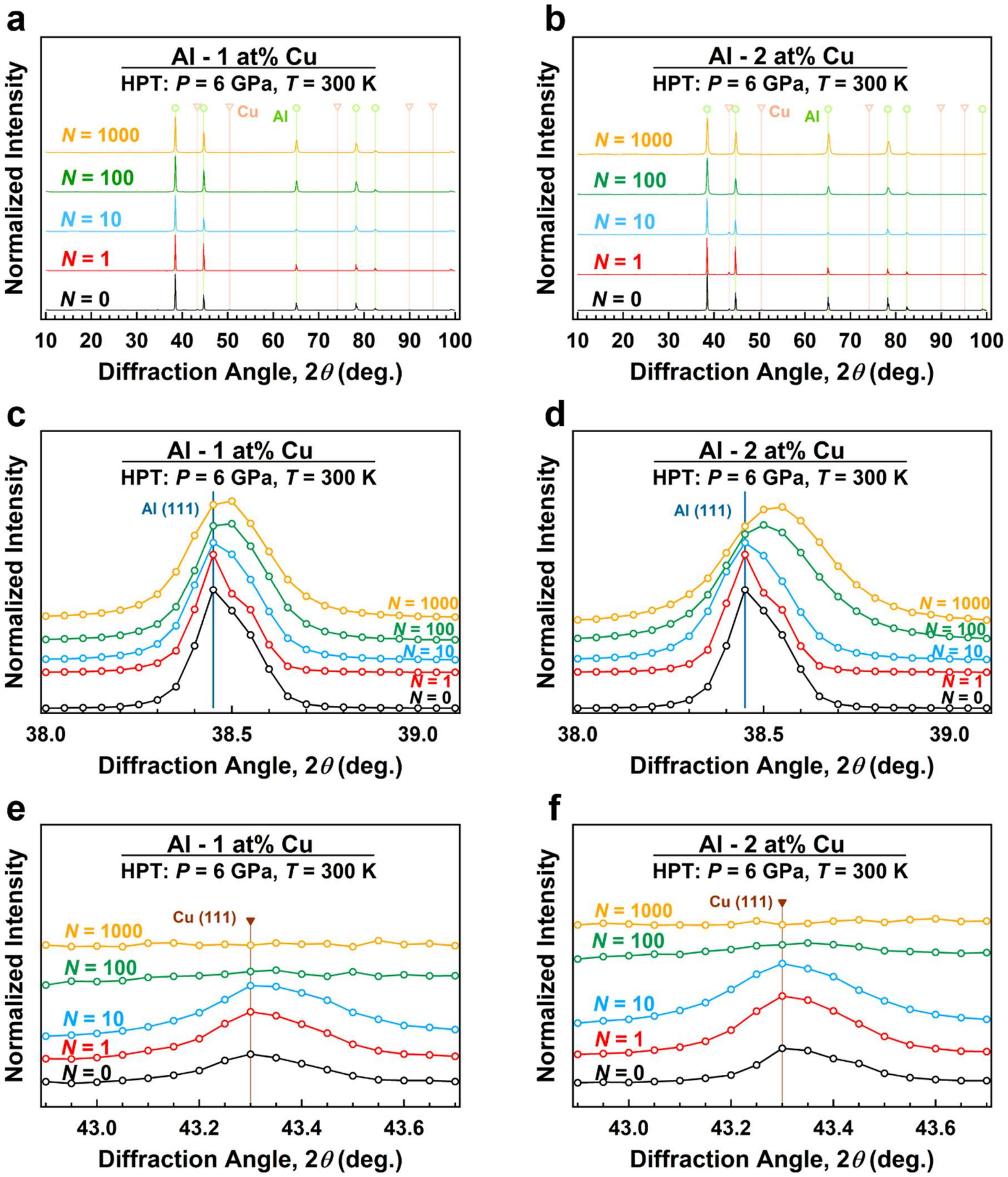

Fig. 1. Solid-state reaction in Al–Cu system and disappearance of pure copper by ultra-SPD. (a,b) Full XRD patterns, (c,d) enlarged views of the Al(111) peak, and (e,f) enlarged views of the Cu(111) peak for (a, c, e) Al – 1% Cu and (b, d, f) Al – 2% Cu samples before and after HPT processing for $N$ = 1, 10, 100 and 1000 rotations.

The Vickers microhardness distributions for (a, c) the Al – 1% Cu and (b, d) Al – 2% Cu samples processed by HPT for 1, 10, 100 and 1000 rotations are presented in Fig. 2. Panels (a) and (b) display the microhardness as a function of the radial distance from the disc center, while panels (c) and (d) plot the microhardness against the shear strain. Overall, with increasing HPT rotations and shear strain, the microhardness of all samples increases significantly. As shown in the radial distribution measurements in Fig. 2a and 2 b, regions furthest from the center of the disc exhibit the most dramatic hardening response. Plotting Vickers microhardness against the equivalent shear strain in Fig. 2c and 2d reveals a classical curve for the hardening response. The hardness rises rapidly at the early stage of deformation and reaches a saturation state at higher rotations. The hardness plateau reached across the entire disc at $N = 1000$ indicates that a steady-state microstructural equilibrium has been established, beyond which further mechanical input yields no additional macroscopic hardening [21].

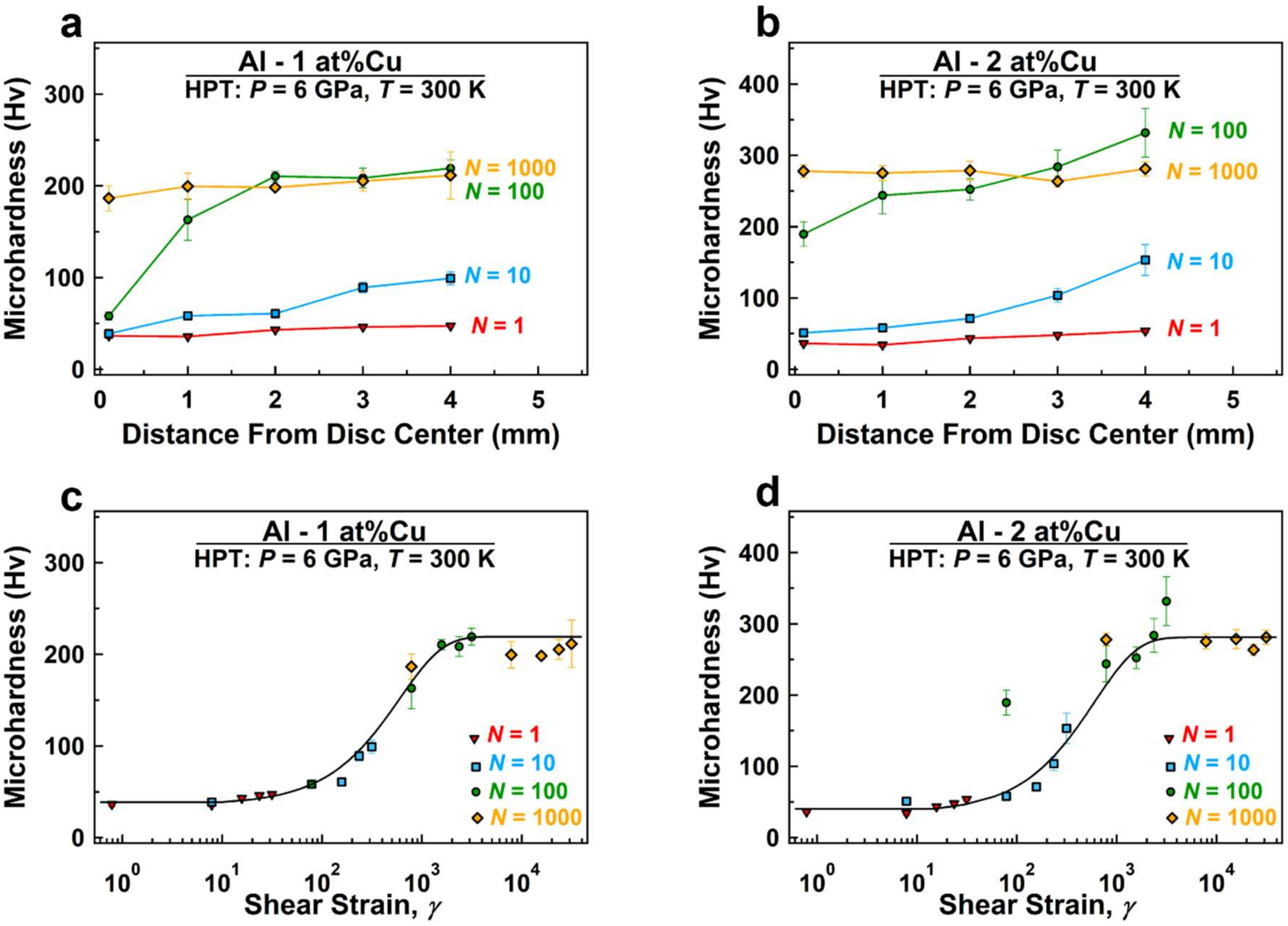

Fig. 2. Increasing hardness to steady-state levels in Al–Cu system by ultra-SPD. Vickers microhardness distributions against (a, b) radial distance from the disc center and (c, d) shear strain for (a, c) Al – 1% Cu and (b, d) Al – 2% Cu samples processed by HPT for $N = 1$, 10, 100 and 1000 rotations:

Fig. 3 displays the SEM micrographs obtained from the center, middle and edge regions of the Al – 1% Cu discs, along with corresponding copper EDS maps from the middle region, after HPT processing for (a–d) 1, (e–h) 10, (i–l) 100 and (m–p) 1000 rotations. The backscattered electron images clearly show that the macroscopic distribution of particles is highly dependent on the degree of deformation. At the initial stage of $N = 1$, macroscopic patches of unreacted copper are randomly scattered across the matrix. By increasing rotations to $N = 10$, these distinct copper domains are stretched into highly elongated, lamellar-like bands aligned parallel to the shear direction, highlighting the intense co-deformation of the constituent metals under severe shear. At $N = 100$ rotations, the particles exhibit a typical heterogeneous distribution within the Al matrix. The previously continuous Cu-rich layers are fractured due to mechanical instability, breaking apart into discrete micro-scale particles. This mechanical fragmentation leaves distinct alternating regions within the microstructure: heavily populated intermetallic "hard" zones and relatively particle-free "soft" zones. Conversely, when the deformation increases to $N = 1000$ rotations, the particle distribution becomes highly uniform, and their sizes become extremely small. The continuous shear strain effectively scatters the intermetallic nanoparticles across the entire volume of the aluminum matrix. Consequently, the distinct "hard" and "soft" domains vanish and are replaced by a homogeneous field of finely dispersed particles, closely resembling the outcome of a traditional thermal precipitation process but achieved entirely through mechanical means [33].

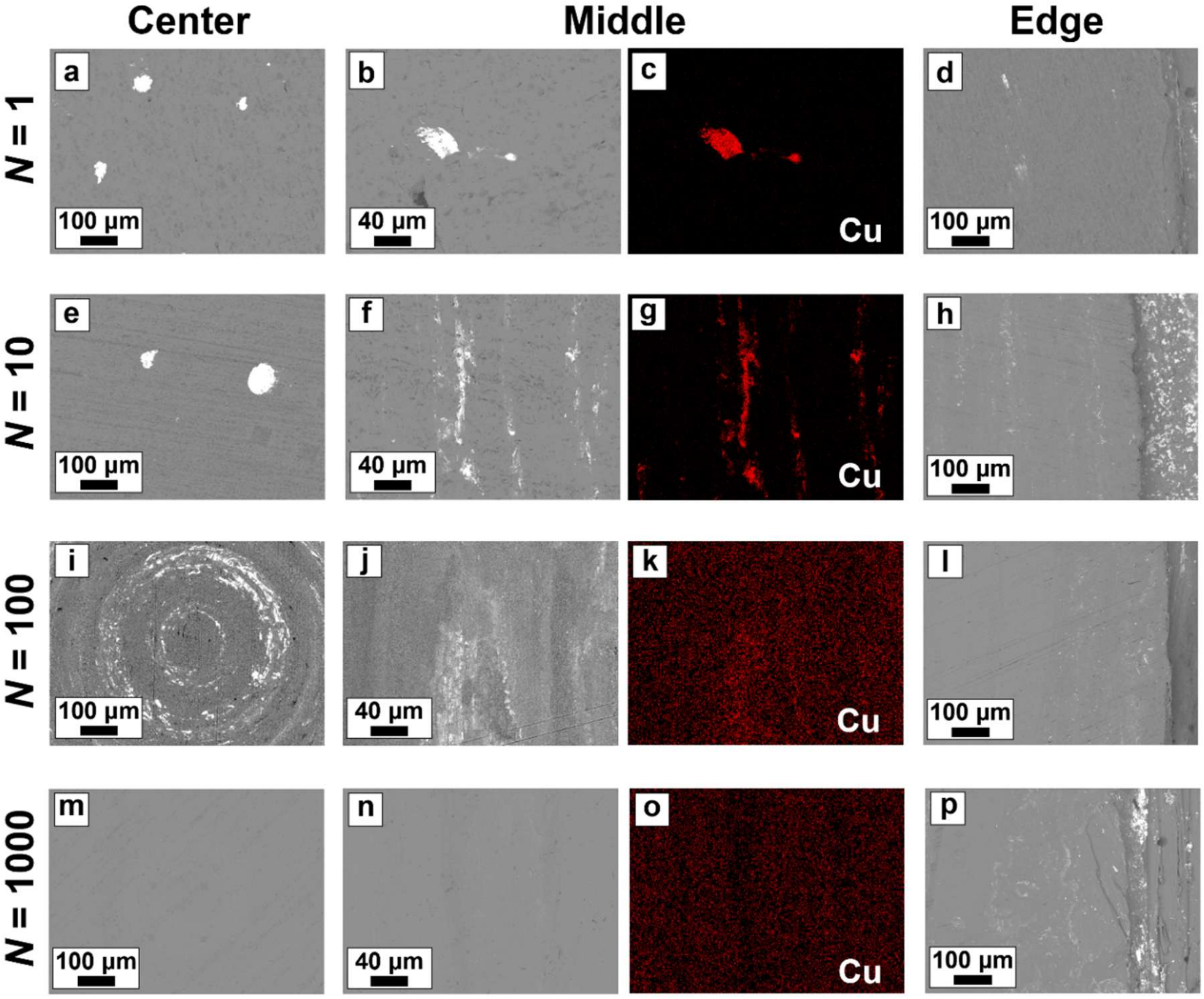

Fig. 3. Transition from heterogeneous distribution of copper particles to homogeneous distribution in Al–Cu system by ultra-SPD. SEM micrographs obtained from the center, middle and edge regions, together with corresponding copper EDS maps from the middle region for Al – 1% Cu samples after HPT processing for (a–d) $N = 1$, (e–h) $N = 10$, (i–l) $N = 100$ and (m–p) $N = 1000$ rotations.

Fig. 4 illustrates the SEM micrographs obtained from the center, middle and edge regions of the Al – 2% Cu discs and copper EDS maps from the middle region for the Al – 2% Cu samples after HPT processing for (a–d) 1, (e–h) 10, (i–l) 100 and (m–p) 1000 rotations. Compared with the Al – 1% Cu sample, the overall volume fraction of Cu-rich particles is significantly higher, as the increased solute content naturally results in a denser population of intermetallics. Despite this higher concentration, a similar microstructural evolution to a heterogeneous distribution is observed during deformation. However, transition from continuous lamellae at early stages to full homogeneity cannot be achieved in this alloy even after $N = 1000$. The difference in the behavior of the two alloys toward homogeneity is due to different copper content, where larger fractions of copper make achieving homogeneity more difficult. Since nanoscale heterogeneity and a transition to homogeneity for Cu-rich phases could not be achieved for the Al – 2% Cu alloy, this alloy was not further examined by TEM or APT.

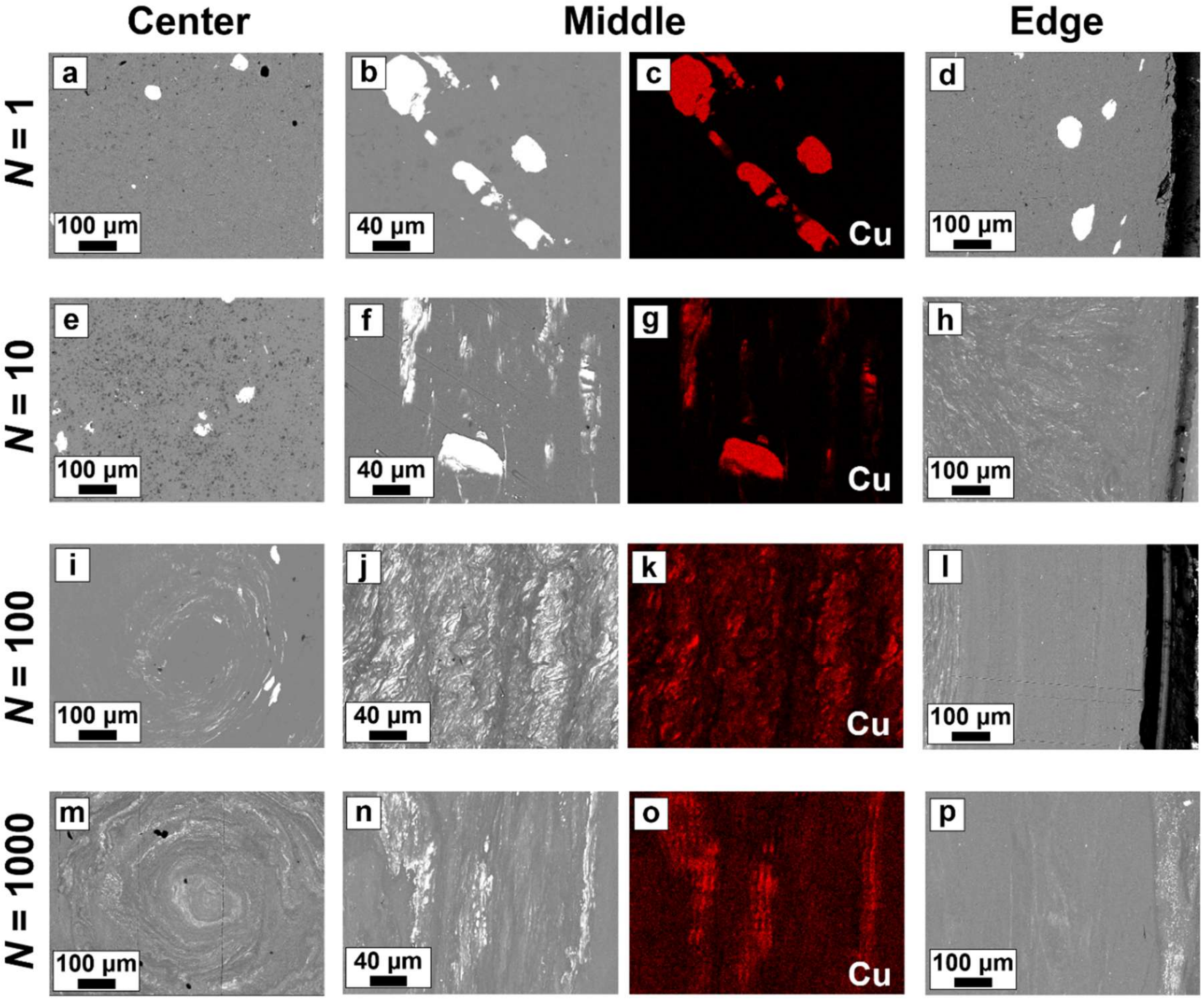

Fig. 4. No homogeneous distribution of Cu-rich phases in Al–Cu system with high copper content after ultra-SPD. SEM micrographs obtained from the center, middle and edge regions, together with corresponding copper EDS maps from the middle region for Al – 2% Cu samples after HPT processing for (a–d) $N = 1$, (e–h) $N = 10$, (i–l) $N = 100$ and (m–p) $N = 1000$ rotations.

Fig. 5 presents the microstructural characterization of the Al – 1% Cu sample after HPT processing for (a, c, e, g) 100 and (b, d, f, h) 1000 rotations. Panels (a) and (b) show the SEM images, (c) and (d) display the BF TEM images, (e) and (f) provide the DF TEM images and (g) and (h) exhibit the corresponding SAED patterns. High-magnification microstructural observations reveal significant differences between the $N = 100$ and $N = 1000$ samples. The high-magnification SEM images highlight the macroscopic heterogeneous distribution of Cu-rich phases after $N = 100$ and a homogeneous distribution after $N = 1000$. TEM imaging reveals the UFG nature of the samples, consistent with the ring-shaped form of SAED patterns. Examination of several DF TEM images shows that the grain size of the Al – 1% Cu sample (measured for over 100 grains in DF images) is approximately 130 ± 75 nm at $N = 100$, which further refines to 57 ± 37 nm at $N = 1000$. This indicates that the aluminum matrix maintains a UFG structure throughout the HPT process. The reduction in grain size between $N = 100$ and $N = 1000$ suggests that while grain refinement reaches a near-steady state, the continuous shearing and uniform dispersion of the hard nanoparticles help to effectively pin grain boundary migration to reduce the grain size [26]. The average grain size of 57 nm, which is extremely small for HPT-processed aluminium [34] and Al-based alloys [26], is achieved by interaction of the aluminium matrix with Cu-rich phases.

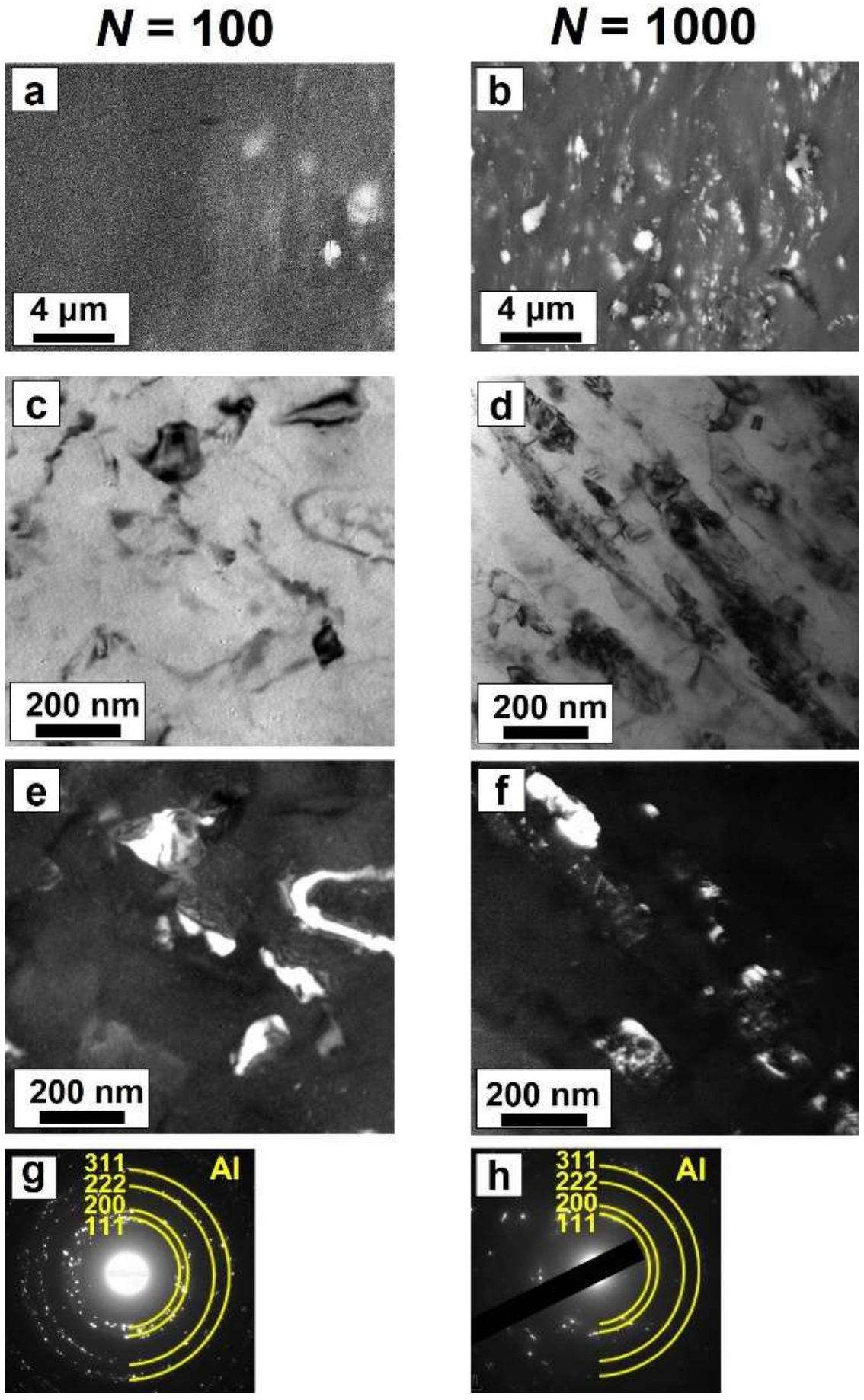

Fig. 5. Formation of nanograins in Al–Cu system by ultra-SPD. (a,b) SEM images, (c,d) BF TEM images; (e,f) DF TEM images, (g,h) SAED patterns for Al – 1% Cu sample after HPT processing for (a, c, e, g) $N = 100$ and (b, d, f, h) $N = 1000$ rotations.

Fig. 6 displays the HRTEM images of the Al – 1% Cu sample processed by HPT, with insets showing enlarged lattice images, where Fast Fourier Transform (FFT) patterns are used for phase identification. Panel (a) captures the sample after 100 rotations, while panels (b) and (c) capture the sample after 1000 rotations. These analyses reveal microstructural features and intermetallic particle formation. In the $N = 100$ sample, a tetragonal $Al_2Cu$ (θ phase) intermetallic compound is identified along the [100] zone axis. The $N = 1000$ sample exhibits two distinct features. Fig. 6b shows the UFG Al FCC matrix in the [110] zone axis with two sets of intersecting dislocations, reflecting the high dislocation density accumulated under extreme shear strain. Fig. 6c reveals the presence of a monoclinic AlCu intermetallic along the [301] zone axis. These crystallographic observations demonstrate that the phase assemblage evolves with increasing HPT rotations, transitioning from pure copper to $Al_2Cu$ and AlCu intermetallics. The formation of intermetallics by HPT processing of powder mixtures was also reported in other Al–based systems such as Al–Au [27] and Al–Ni [35].

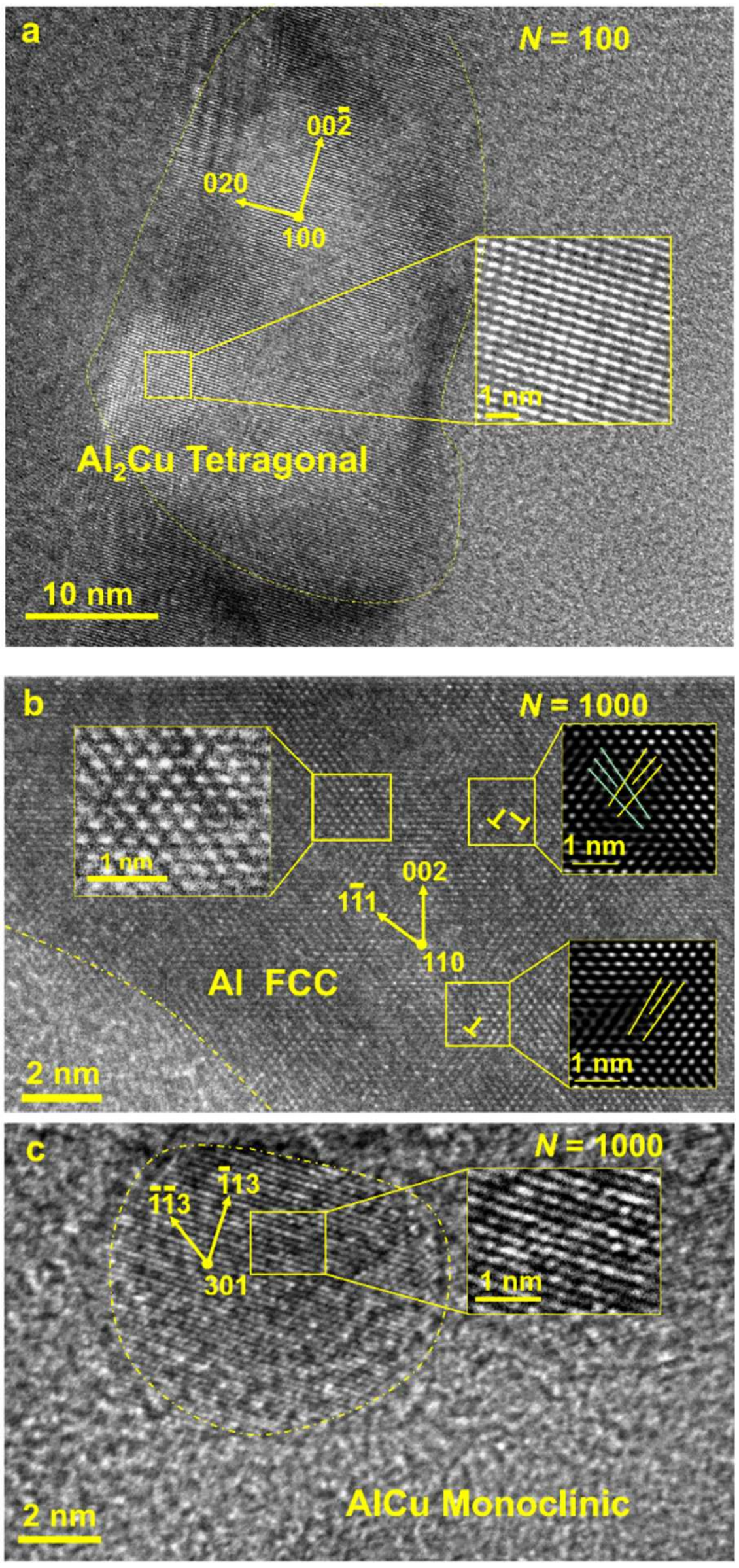

Fig. 6. Formation of $Al_2Cu$ and AlCu intermetallics and dislocations in Al–Cu system by ultra-SPD. HRTEM images of the Al – 1% Cu sample processed by HPT for (a) $N = 100$ and (b, c) $N = 1000$ rotations, where (a) shows $Al_2Cu$ intermetallic with a tetragonal structure, (b) shows FCC aluminium matrix with dislocations and (c) shows AlCu intermetallic with a monoclinic structure. Insets show enlarged lattice images.

Fig. 7 provides two sets of STEM analyses for the Al – 1% Cu sample processed by HPT for 100 rotations, where (a) and (b) are BF STEM images, (c) and (d) are HAADF STEM images highlighting Cu-rich particles with bright contrast and (e) and (f) are the corresponding Cu elemental maps. The elemental mapping and imaging reveal the presence of different types of intermetallic particles with an average size of 66 ± 20 nm at this intermediate deformation stage, including AlCu and $Al_4Cu_9$. Although $Al_4Cu_9$ could not be detected by TEM, the formation of this intermetallic during HPT processing was also reported in an earlier publication [28]. The presence of these different intermetallic phases ($Al_2Cu$, AlCu and $Al_4Cu_9$) highlights the dynamic and non-equilibrium nature of the diffusion process during SPD. As atoms are forced across interfaces by heavy shear, localized variations in chemical stoichiometry momentarily stabilize these intermediate phases. These metastable phases are expected to evolve toward the thermodynamically stable $Al_2Cu$ configuration by further processing.

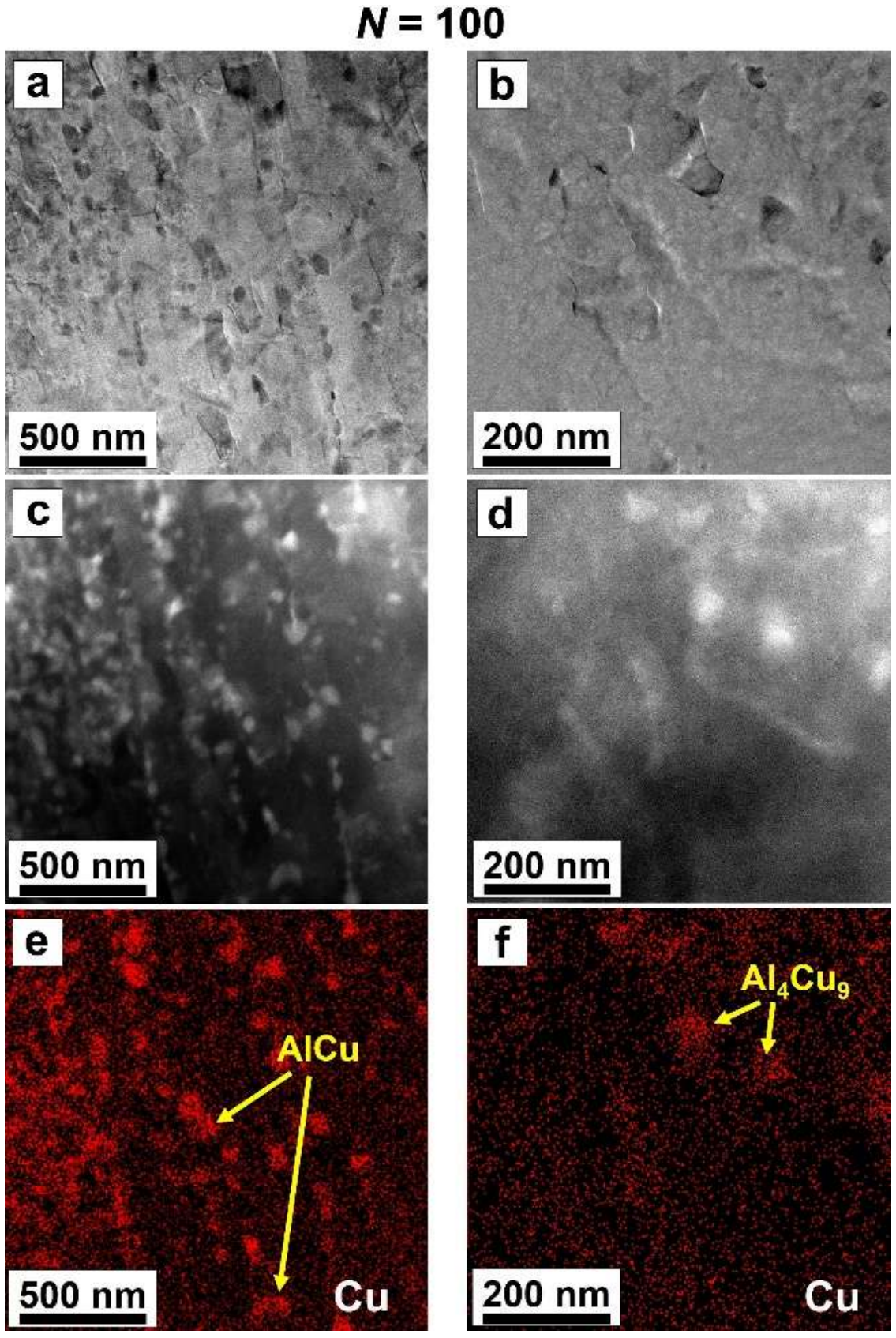

Fig. 7. Formation of AlCu and $Al_4Cu_9$ nanoparticles in Al–Cu system by ultra-SPD. (a, b) BF STEM images, (c, d) HAADF STEM images and (e, f) corresponding copper elemental maps for Al – 1% Cu sample processed by HPT for $N$ = 100 rotations. Intermetallics were recognized by EDS quantitative analyses.

To obtain further atomic-scale insights into the elemental redistribution and intermetallic formation, APT was performed. Fig. 8 (together with Supporting Video S1) and Fig. 9 (with Supporting Video S2) illustrate the 3D atomic reconstructions and 1D concentration profiles for the $N$ = 100 and $N$ = 1000 specimens, respectively. For the $N$ = 100 specimen, nanoscale $Al_2Cu$ intermetallic compounds, which are consistent with the prior TEM observations, are clearly resolved within the analyzed volume. Solute enrichment is explicitly observed at the local regions (indicated by S), confirming the occurrence of supersaturation, which agrees with XRD peak shifts of aluminum. Both the 3D mapping and 1D concentration profile signify pronounced grain boundary segregation of copper. Such copper segregation was often observed in Al–Cu alloys when they were processed by HPT [36-38]. The APT analysis of the $N = 1000$ specimen detects nano-sized $Al_2Cu$ intermetallic particles. Furthermore, the 3D reconstruction displays a well-defined planar enrichment of copper atoms along the grain boundaries. Notably, the 1D concentration profile across a grain boundary demonstrates a high localized peak corresponding to segregation; however, unlike the $N = 100$ sample, the baseline copper concentration remains significantly elevated and never drops back to zero even deep into the grain interior. This elevated baseline profile directly demonstrates the concurrent occurrence of pronounced supersaturation. The occurrence of segregation and supersaturation was widely reported in severely deformed alloys [35].

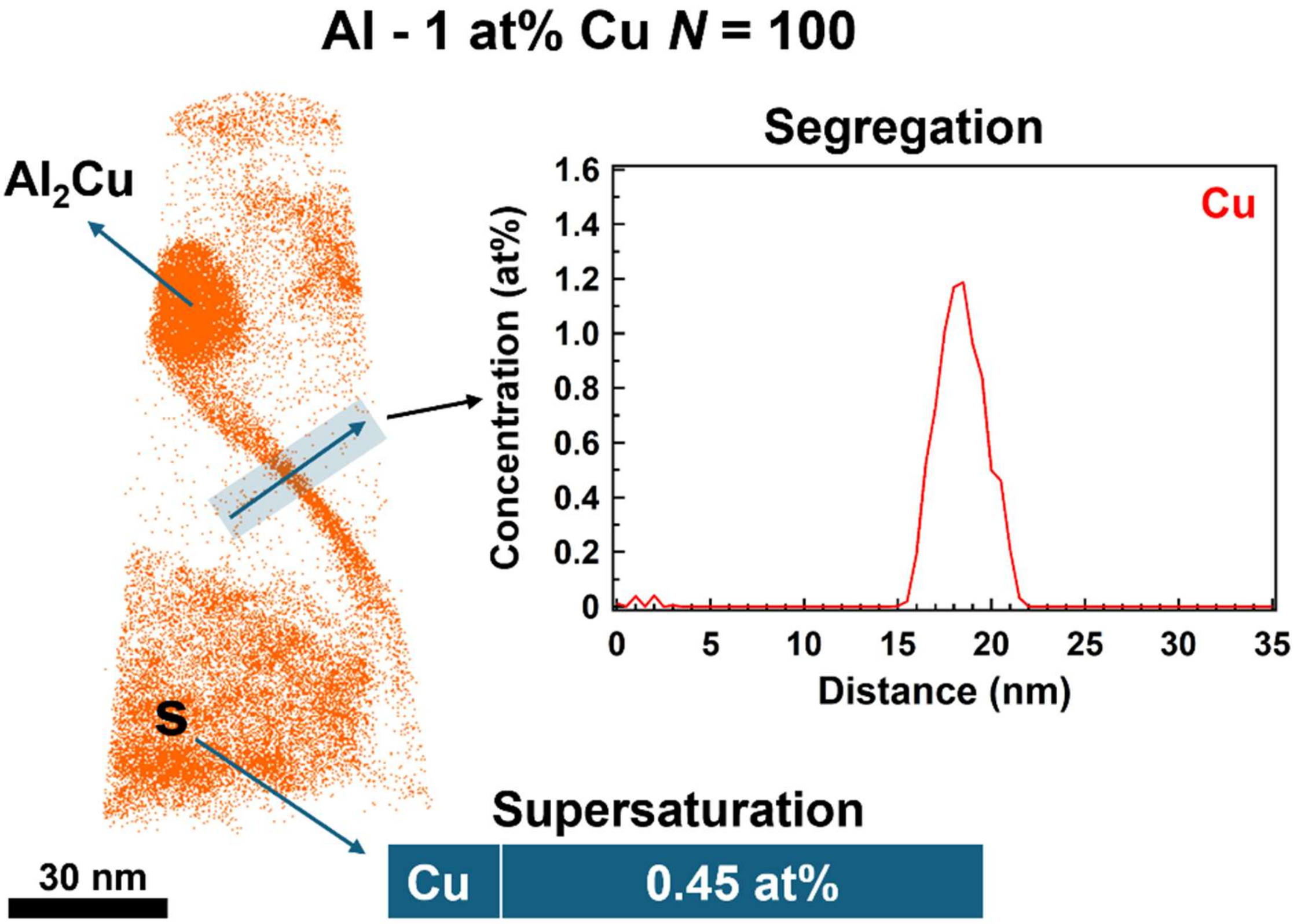

Fig. 8. Formation of intermetallics, segregation and supersaturation in Al–Cu system by ultra-SPD. APT data of the Al – 1%Cu sample processed by HPT for $N = 100$ rotations, including the 3D atomic reconstruction, the localized composition analysis of region S and 1D concentration profile.

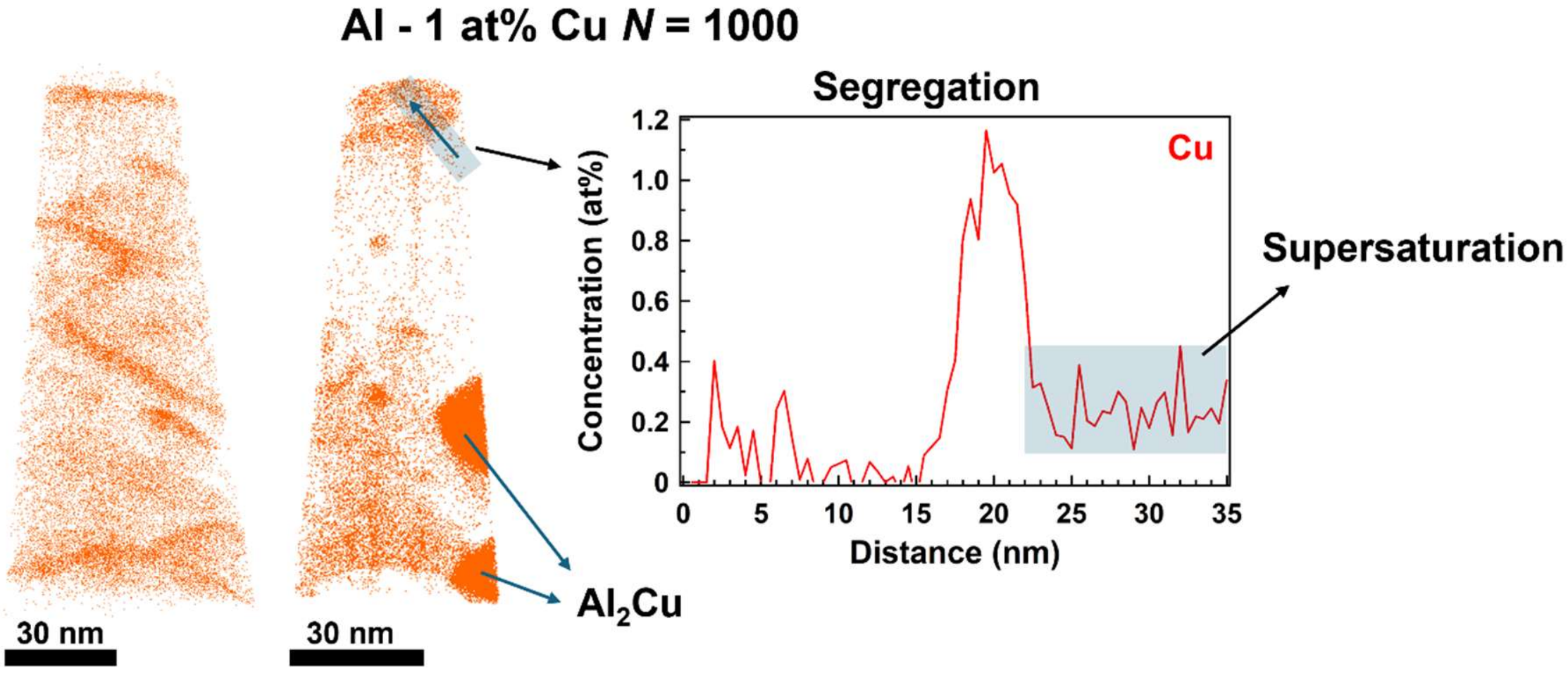

Fig. 9. Formation of intermetallics, segregation and supersaturation in Al–Cu system by ultra-SPD. APT data of Al – 1% Cu sample processed by HPT for $N$ = 1000 rotations, including 3D atomic reconstruction and 1D concentration profile.

Fig. 10 displays the engineering stress–strain curves for the (a) Al –1% Cu and (b) Al – 2% Cu samples after HPT processing for 1, 10, 100 and 1000 rotations. Table 1 also presents the values for the ultimate tensile strength and elongation to failure for all the samples. The macroscopic mechanical responses clearly reflect the microstructural evolution discussed above. Tensile tests show that both samples after $N$ = 1 exhibit low strength, negligible uniform ductility and large elongation to failure after necking. With increasing rotations to $N$ = 10, strength, uniform ductility and total elongation to failure improve in both alloys due to the initiation of dissolution of copper in aluminum. The Al – 1% Cu sample with a heterogeneous structure after $N$ = 100 exhibits an ultimate tensile strength of 605 MPa and 5% uniform ductility. These results are promising, particularly because a strength of over 600 MPa is achieved by the addition of only 1 at% Cu. The presence of strain hardening is clearly evident in the tensile curve, allowing the material to plastically deform uniformly before localized necking occurs. A balance between strength and ductility is rarely achieved in UFG metallic systems [39]. In contrast, the homogeneous Al – 1% Cu sample after $N$ = 1000 shows high strength but breaks in the elastic region. The Al – 2% Cu sample after $N$ = 100 and $N$ = 1000 exhibits brittle behavior due to the presence of a large fraction of intermetallic phases. Despite the failure of the Al – 2% Cu sample in the elastic region, a high strength is expected in this material because of the high concentration of the alloying additive in the UFG structure. Earlier studies reported that UFG commercial Al–Cu–Mg alloy (A2024) can exhibit tensile strengths as high as 1 GPa after processing by HPT [37,40]. although it was shown by Masuda et al. that plasticity is achieved only under micro-tensile testing conditions (no ductility was achieved using conventional tensile testing) [40].

To place the present tensile property results in context, Fig. 10c compares the ultimate tensile strength and elongation of the present Al – 1% Cu sample processed for $N$ = 100 with available tensile data for dilute binary Al–Cu alloys of comparable composition (approximately 2–2.3 wt% Cu) processed by casting, aging, rolling, ARB, ECAP, and ECAP followed by aging [41-45]. The data follow the classical strength–ductility trade-off, with the highest strength of 382 MPa obtained by ECAP. In contrast, the present heterogeneous HPT microstructure reaches 605 MPa, approximately 1.6 times higher than that of the ECAP-processed material, while still retaining comparable uniform elongation (~5%) and clear strain hardening. This indicates that heterogeneous precipitation hardening shifts the strength–ductility balance rather than simply moving along the conventional trade-off curve.

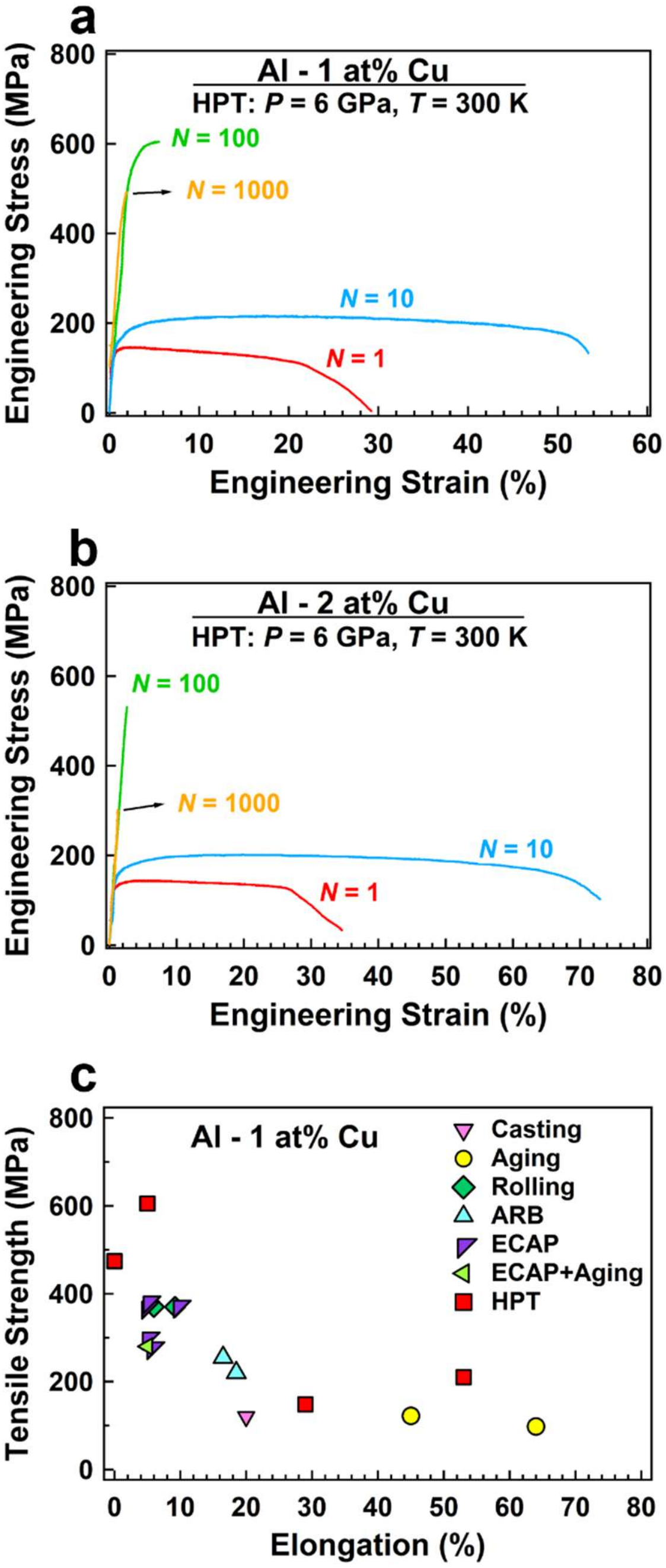

Fig. 10. Achieving strength-ductility synergy in Al–Cu system with 1 at% Cu after intermediate stage of ultra-SPD. Engineering stress–strain curves of (a) Al – 1% Cu and (b) Al – 2% Cu samples after HPT processing for $N = 1$, 10, 100 and 1000 rotations. (c) Comparison of ultimate tensile strength and elongation of the present Al – 1% Cu sample after $N = 100$ with literature data for dilute binary Al–Cu alloys of comparable composition (approximately 2–2.5 wt% Cu) processed by casting, aging, rolling, ARB, ECAP, and ECAP+Aging [41-45].

Table 1. Ultimate tensile strength (UTS) and elongation to failure for Al – 1% Cu and Al – 2% Cu samples after HPT processing for $N = 1$, 10, 100 and 1000 rotations.

| | Al – 1% Cu | | Al – 2% Cu | |
|---|---|---|---|---|
| | UTS (MPa) | Elongation (%) | UTS (MPa) | Elongation (%) |
| $N = 1$ | 146 | 29 | 144 | 34 |
| $N = 10$ | 217 | 53 | 201 | 72 |
| $N = 100$ | 605 | 5 | 533 | 0 |
| $N = 1000$ | 491 | 0 | 302 | 0 |

## 5. Discussion

In an attempt to explore strategies to develop lightweight alloys with high strength and good ductility, which is essential for the automotive and aerospace industries [1-7], this study examines effective control of heterogeneous precipitate structures in the Al–Cu system via HPT processing. By systematically selecting two compositions and varying the number of torsional rotations, it is shown that SPD is not just a tool for grain refinement, but a highly tunable process capable of generating intermetallics and controlling their spatial distribution to achieve strength-ductility synergy in aluminum alloys. A few questions need to be discussed regarding these findings: (i) how such a large fraction of intermetallics could be formed at ambient temperature despite slow interdiffusion of copper in aluminum, (ii) what the mechanism of the formation of heterogeneous intermetallic particles is, and (iii) what the mechanism behind strength-ductility synergy in heterogeneous precipitation hardening is.

Regarding the first question, to understand the kinetic origin of this rapid intermetallic formation, theoretical diffusion calculations were performed based on the simple diffusion relation $x = \sqrt{Dt}$, where $x$ represents the diffusion path length (taken as half the measured intermetallic particle width), $D$ is the diffusion coefficient and $t$ is the processing time derived from the HPT rotations and rotation speed (60 seconds per rotation). By substituting the experimentally observed particle size for different intermetallics, the effective interdiffusion coefficients for the Al–Cu system at $N = 100$ and $N = 1000$ were back-calculated and plotted in Fig. 11 as a function of copper content in comparison with reference data from the literature [46]. The data from the literature were used to calculate the diffusion coefficient at $T = 300$ K and $P = 6$ GPa through $D = D_0 \exp[-(Q+PV)/RT]$, where $D_0$ is the pre-exponential frequency factor, $Q$ is the activation energy, $V$ is the activation volume ($6.1 \text{x} 10^{-6}$ $m^3$/mol [28]) and $R$ is the gas constant. Although the data for grain boundary diffusion and surface diffusion are not available in the literature, their activation energies were considered $1/2$-$2/3 Q_L$ ($Q_L$: activation energy for lattice diffusion) and $1/4$-$1/3 Q_L$, respectively (the pre-exponential frequency factor $D_0$ was assumed to be the same for lattice, grain boundary and surface diffusion). The results reveal that the diffusion coefficients during HPT fall within the surface diffusion band of the reference data. This places the effective atomic mobility during HPT many orders of magnitude above conventional lattice diffusion at room temperature, a regime where solid-state interdiffusion would normally be entirely negligible [47]. This extraordinary enhancement of diffusivity is attributed to the massive concentration of strain-induced non-equilibrium vacancies which can be generated by SPD in both metallic [28,48] and non-metallic phases [49,50]. The continuous plastic flow introduces an immense density of point defects into the crystal lattice, which act as rapid transit pathways for copper atoms migrating into the Al matrix, driving interfacial chemical reactions that would otherwise require thermal activation of several hundred degrees Celsius [46].

Concerning the analysis in Fig. 11, it should be emphasized that the $x = \sqrt{Dt}$ analysis is intended only to provide an order-of-magnitude effective interdiffusion coefficient, not a fundamental diffusion coefficient. Although fragmentation, grain-boundary diffusion, interface migration and possible local heating all occur during HPT, the formation of any intermetallic still requires net atomic transport of copper into the aluminum lattice, so interdiffusion remains the rate-limiting step. Fragmentation and interface migration mainly increase the interfacial area and shorten the transport distance, effects that are reflected in the measured particle size used for $x$. Moreover, it should be noted that the assumptions $Q$ = 1/2-2/3 $Q_L$ and 1/4-1/3 $Q_L$ with identical $D_0$ for grain-boundary and surface diffusion are approximations adopted based on limited available data in the literature [40], and thus, the plotted $D$ values carry an order-of-magnitude uncertainty. Such approximations have been used earlier for HPT-processed Al–Cu [28] and Al–Zr [51] systems under comparable pressure and strain conditions.

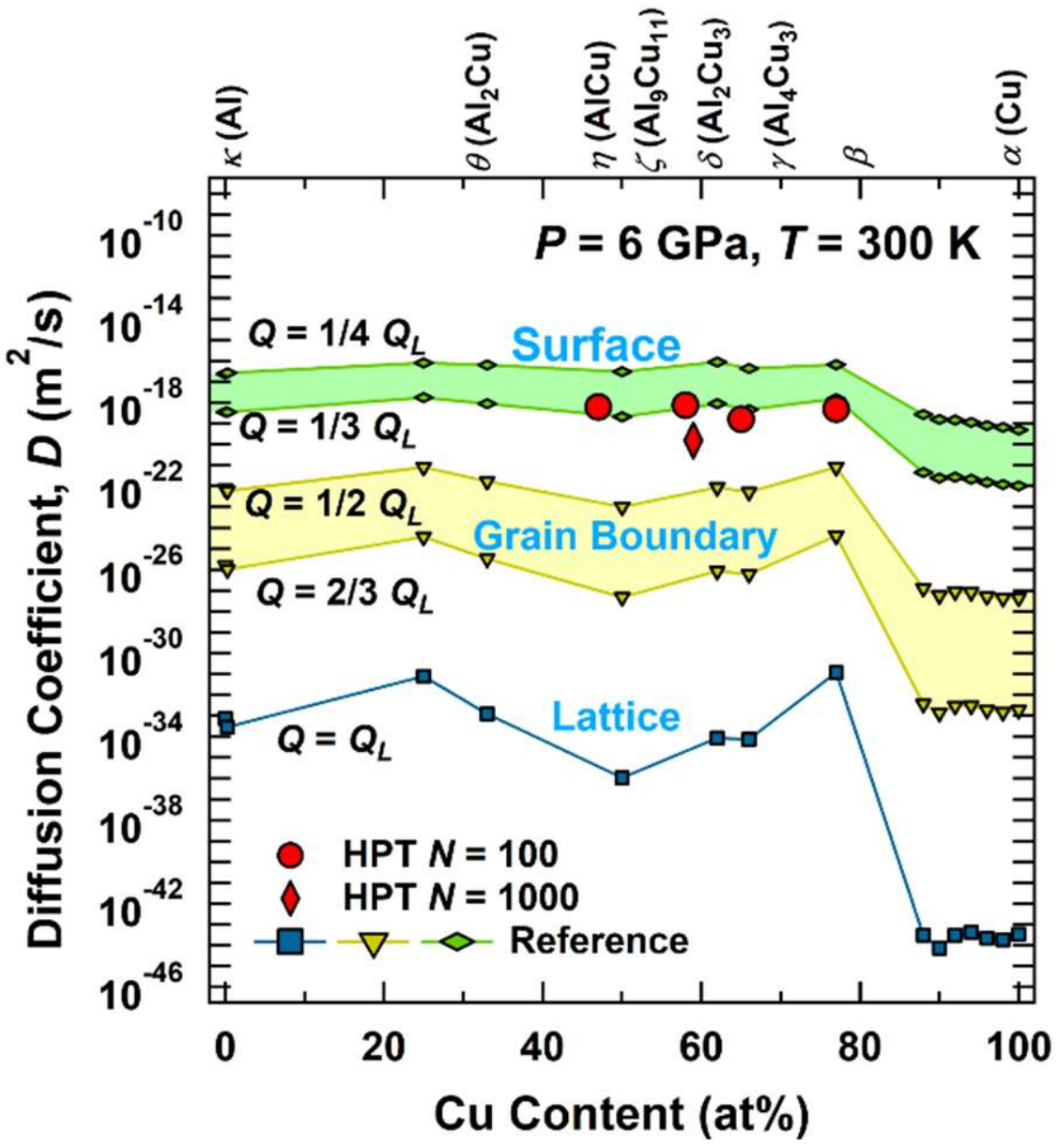

Fig. 11. Ultrafast diffusion in Al–Cu system during ultra-SPD. Calculated diffusion coefficients of copper in Al – 1% Cu processed by HPT for $N$ = 100 and 1000 turns (red symbols), in comparison with lattice diffusion ($Q = Q_L$), grain-boundary diffusion ($Q$ = 1/2-2/3$Q_L$) and surface diffusion ($Q$ = 1/4-1/3$Q_L$) in Al–Cu system.

Regarding the second question, the formation process of heterogeneous structures can be described by the nature of mechanical alloying via HPT. The evolution of microstructure in the Al–Cu system under torsional strain follows a predictable, multi-step kinematic sequence that governs the final mechanical behavior. At the initial stage of co-deformation of aluminum and copper, a continuous intermetallic compound layer forms at the interface of aluminum and copper through reactive diffusion. The intense shear brings pristine metallic surfaces into intimate contact, and the vacancy-accelerated diffusion quickly creates a layer of transitional Al–Cu compounds sandwiching the elemental copper layers. Subsequently, under intense shear strain, the brittle compound layer fractures and breaks into micron- to nanoscale particles, resulting in a heterogeneous distribution: intermetallic-rich regions close to copper particles and intermetallic-poor regions far away from the copper particles. Because these intermetallic layers are hard and lack the ductility of the surrounding FCC matrix, they cannot sustain continuous plastic flow. With further strain (e.g., after $N$ = 1000), the heterogeneity is significantly dispersed due to continuous mixing of intermetallics and aluminum matrix, although the presence of AlCu and $Al_4Cu_9$ intermetallics suggests that the thermodynamically stable state containing only pure aluminum and $Al_2Cu$ particles (similar to that after conventional precipitation hardening) could not be achieved even after $N = 100$. Fig. 12 schematically shows the evolution of phases during HPT. Similar phase evolution can occur during mechanical alloying by SPD and ultra-SPD in other systems as well [22,27].

It should be noted that despite the validity of the mechanisms explained in Fig. 12, quantitative fractions of the individual intermetallic phases in each deformation stage could not be determined in this study because their fractions are below the XRD detection limit. Conventional TEM/SAED is not suitable for statistically reliable phase-fraction quantification, while precession-based phase mapping (e.g. ASTAR), which could partially address this issue, was not available for this study. The apparent differences among STEM-EDS, FFT, SAED and APT regarding the detection of the different intermetallics, including $Al_4Cu_9$, are attributed to their different sampling volumes and particle-size ranges: STEM-EDS probed relatively large particles, SAED averaged over a larger selected area and required sufficient diffracted intensity, whereas FFT and APT focused on much smaller volumes. These observations are therefore not contradictory but reflect the different sampling volumes and detection limits of the techniques.

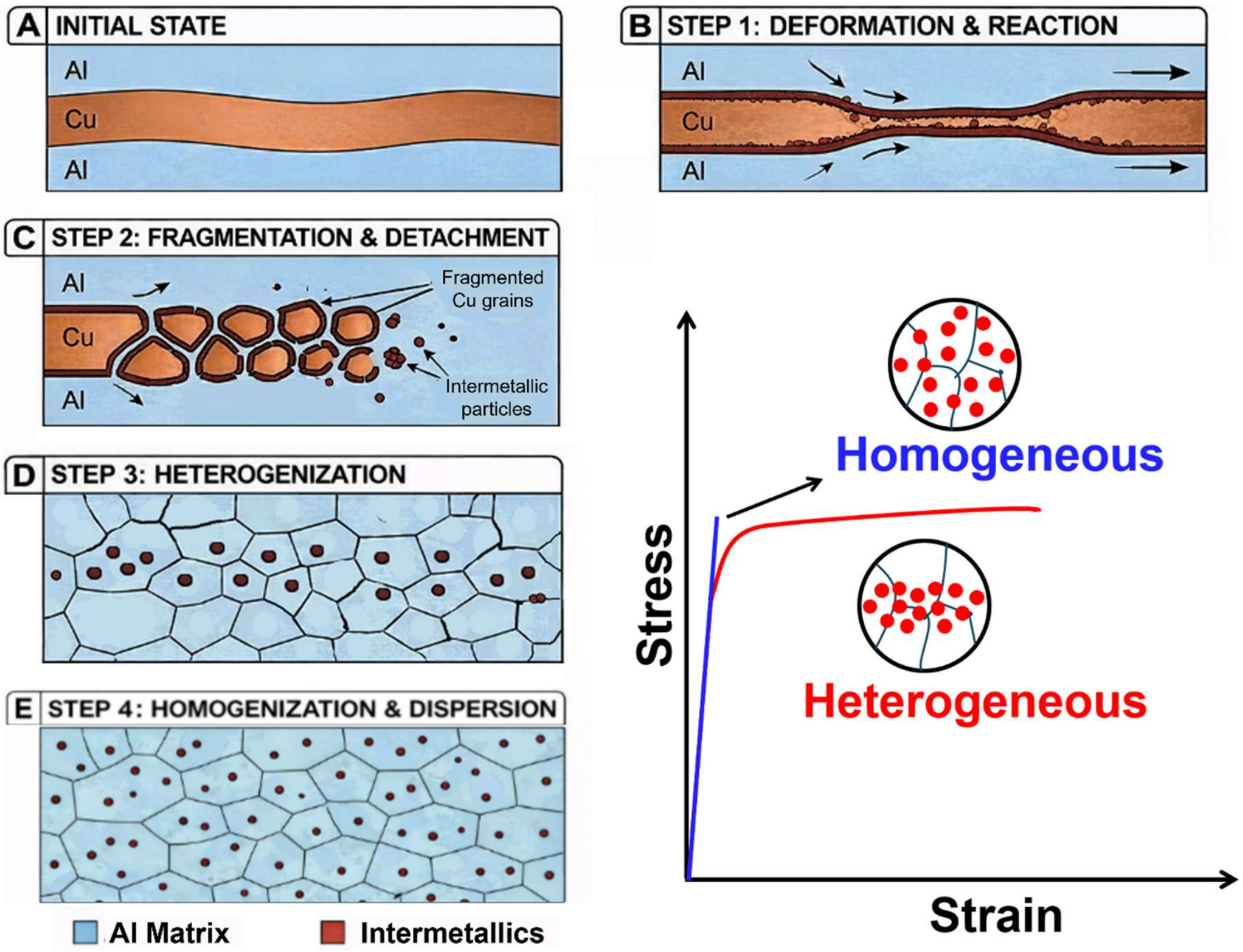

Fig. 12. Proposed mechanism for the microstructural evolution from heterogeneous to homogeneous in Al–Cu alloys during HPT processing, and their expected tensile stress-strain curves.

Regarding the third question, the significant increase in tensile strength of Al–Cu alloys is attributed to the combined effects of Hall–Petch strengthening from ultrafine grains [52], dislocation strengthening due to severe deformation [48] and precipitation strengthening from in situ formed intermetallic nanoparticles [13]. The good ductility of the $N = 100$ sample is mainly attributed to its heterogeneous structure [53-56]. Unlike homogeneous materials that quickly saturate their dislocation-carrying capacity, the alternating microstructural domains handle applied stress in a uniquely cooperative manner. By creating these microstructural domains with varying concentrations of precipitates, the material induces hetero-deformation-induced strengthening and a back-stress mechanism [25,26]. The intermetallic-rich regions (hard zones) bear the majority of the load and provide high strength, while the surrounding intermetallic-poor regions (soft zones) retain good plastic deformation and strain-hardening capability. When macroscopic stress is applied, a strain gradient naturally forms between these differing zones. To accommodate this mismatch, back-stress is generated and geometrically necessary dislocations are accumulated within the softer region. This back-stress phenomenon strengthens the soft regions dynamically while allowing the hard regions to resist early necking [25,26], a phenomenon that is responsible for the high strength and ductility of Al – 1% Cu after $N = 100$. In contrast, the sudden loss of uniform elongation in the homogeneous sample after $N = 1000$ can be well explained by the severe restriction of dislocation mobility in UFG materials. Although the retained strain hardening and measurable uniform elongation at $N = 100$ are basically consistent with back-stress / hetero-deformation-induced strengthening arising from the hetero-zone interaction between intermetallic-dense hard zones and particle-free soft zones [57-59], back stress and hetero-deformation-induced stress were not directly measured in this study.

Before concluding, two limitations of the present strengthening analysis should be noted. First, the post-tensile evolution of the nanoscale intermetallics was not examined because of the authors’ technical limits for FIB lift-out from the mini-tensile gauge sections, and thus, the interpretation of particle evolution during deformation is based on the initial heterogeneous microstructure, the measured strain-hardening response, and literature on hetero-deformation-induced strengthening. Second, a rigorous numerical deconvolution of the 605 MPa strength into Hall–Petch, dislocation, solid-solution/supersaturation, intermetallic/precipitation, and back-stress / hetero-deformation-induced contributions was not attempted because dislocation density and back stress were not independently measured. Using the measured grain sizes ($130 \pm 75$ nm at $N = 100$ and $57 \pm 37$ nm at $N = 1000$), intermetallic particle size ($66 \pm 20$ nm at $\mathrm{N} = 100$), and the measured stress–strain response, the strengthening contributions can be ranked only semi-quantitatively: Hall–Petch and dislocation strengthening from the UFG matrix, solid-solution/supersaturation and grain-boundary segregation, and intermetallic particle strengthening are all expected to contribute, while the retained strain hardening at $N = 100$ is consistent with an additional back-stress/hetero-deformation-induced contribution from the heterogeneous hard/soft zone structure. Direct load–unload–reload testing, diffraction line-profile analysis, and post-mortem TEM/APT are identified as the authors’ future work to quantify these contributions and clarify the contribution of particle distribution to strength and ductility.

In summary, although this study suggests the concept of heterogeneous precipitation hardening is effective for addressing the strength-ductility trade-off relation in strengthening [8-10], future studies should realize this concept on a large scale by using well-known solutionizing, quenching and artificial aging [11-17]. While ultra-SPD continues to contribute to fundamental findings such as precipitation hardening [60], its practical application remains an issue. Anyway, the authors believe that the concept of precipitation hardening developed over a century ago not only can strengthen aluminum alloys [18-20] but also improve their strength-ductility synergy when combined with the heterostructured material concept [25,26]. The findings of this study can be potentially extended to other alloys, as it was shown earlier that the distribution of intermetallic particles can affect the strength-ductility synergy at least in an HPT-processed alloy [61]. Moreover, it is considered that loading–unloading–reloading testing and geometrically necessary dislocation analysis are important approaches for quantitatively evaluating hetero-deformation-induced stress and back-stress strengthening, and for understanding the mechanism underlying the high strength and ductility of heterostructured materials [62,63]. Therefore, such mechanistic analyses should be considered in future work to further clarify the mechanism responsible for the strength–ductility synergy observed in Al–Cu alloys with heterostructured precipitates.

## 6. Conclusion

In this study, heterogeneous intermetallic nanoparticles were introduced into Al–Cu alloys via high-pressure torsion. Instead of traditional thermal aging pathways, ultra-severe plastic deformation was utilized to mechanically force the reactive interdiffusion of elemental aluminium and copper powders, creating a unique phase architecture transitioning from heterogeneous intermetallic distribution to homogeneous distribution. The Al–1 at% Cu alloy with a heterogeneous structure exhibits good mechanical properties, achieving a tensile strength of up to 605 MPa while maintaining 5% uniform elongation. The results demonstrate that not only the presence of precipitates but also their heterogeneous distribution within the matrix plays a crucial role in breaking the strength–ductility trade-off in ultrafine-grained aluminum alloys. These findings provide a conceptual foundation for future scale-up studies aimed at developing advanced structural components with high strength and light weight.

## Data availability

Data will be made available on request.

## CRediT Authorship Contribution Statement

All authors: Conceptualization, Methodology, Investigation, Validation, Writing – review & editing.

## Declaration of Competing Interest

The authors declare no competing financial interests that could affect this study.

## Acknowledgment

The authors thank Mr. Makishi Ishikawa and Mr. Yasuyuki Asahara of Ametek Co., Ltd. for their assistance in coordinating APT analyses. This study was supported in part by the Toyal Light Metal Mirai Foundation, Inc. of Japan, in part by the Joint Usage/Joint Research Grant from the International Research Center for Advanced Light Metal Materials (ILM), Kumamoto University of Japan, and in part by the Japan Science and Technology Agency (ASPIRE JPMJAP2332).

## Supplementary material

Supplementary material of this article contains two videos for 3D elemental mapping by APT for Al – 1% Cu alloy processed by HPT for $N = 100$ and 1000 turns.